\documentclass[fleqn,10pt]{JLA_article}

\usepackage[english]{babel}
\usepackage{booktabs}
\usepackage{graphicx}
\usepackage{hyperref}
\hypersetup{hidelinks,colorlinks,breaklinks=true,urlcolor=color2,citecolor=color1,linkcolor=color1,bookmarksopen=false,pdftitle={Exploring Within-Semester Course Workload Trends},pdfauthor={Conrad Borchers, Zachary A. Pardos}}

\PaperTitle{Exploring Within-Semester Course Workload Trends}

\Authors{Conrad Borchers\textsuperscript{1}, Zachary A. Pardos\textsuperscript{2}}
\affiliation{\textsuperscript{1}Email: \href{mailto:c.borchers@vanderbilt.edu}{c.borchers@vanderbilt.edu}. Address: Peabody College and College of Connected Computing, Vanderbilt University, 230 Appleton Place, Nashville, TN 37203, USA. ORCID iD: \url{https://orcid.org/0000-0003-3437-8979}}
\affiliation{\textsuperscript{2}Email: \href{mailto:pardos@berkeley.edu}{pardos@berkeley.edu}. Address: Berkeley School of Education, University of California, Berkeley, 2121 Berkeley Way, Berkeley, CA 94720, USA. ORCID iD: \url{https://orcid.org/0000-0002-6016-7051}}


\Submitted{}
\Accepted{}
\Published{}
\Volume{}
\Number{}
\Pages{}
\Doi{}

\Notesname{Notes for Practice}

\note{Credit hours obscure weekly workload variation. Models using academic subject and semester timing reduce estimation error for unseen courses by 22\% over a mean baseline.}
\note{Mental effort peaks early when time load is lowest, while time demands increase over the semester.}
\note{About half of workload variation occurs between courses, one fifth between weeks within courses, and one quarter among students rating the same course-week.}
\note{For academic advising and curriculum planning, institutional course data provide initial workload estimates, while repeated student workload ratings improve forecasts. LMS activity adds little predictive value.}

\Abstract{
Course workload shapes students' learning experiences in college. Analytics typically summarize workload at the course or semester level, such as through credit units. These measures obscure week-level variations in workload and their longitudinal trends. We produce week-level course load analytics to examine whether temporal workload reflects stable differences between courses, institution-wide semester trends, subject-specific patterns, and students' weekly activity in the learning management system. We analyze 2,235 weekly ratings from 52 students across 122 undergraduate courses, including repeated measures of time load, mental effort, and psychological stress. Workload varied across weeks within courses, alongside substantial differences between courses. For combined workload, 54\% of variation occurred between courses, 21\% between weeks within the same course, and 25\% among students experiencing the same course-week. We then make novel observations about each dimension's distinct trajectories. Mental effort showed an early local peak when time load was lowest, while time demands increased as the semester progressed. We then examine how well course characteristics, semester timing, subject context, and weekly LMS activity recover these patterns. A model using subject-family membership together with semester week, a quadratic week trend, and a spring-break indicator reduced error in estimating weekly workload for previously unseen courses by 22\% relative to a mean baseline. Subject-family membership accounted for most of this improvement. Adding same-week Moodle activity provided no reliable improvement. Temporal course load analytics therefore require distinguishing stable course differences from shared and subject-specific semester patterns. Pairing institutional context with repeated measures of students' experienced workload could support academic advising and help students anticipate and plan for demanding periods.
}

\begin{document}
\raggedbottom
\maketitle
\thispagestyle{fancy}

\section{Introduction}
\addcontentsline{toc}{section}{Introduction}

Course workload shapes students’ learning experiences in higher education. Students in the US exercise a high degree of elective choice, deciding which courses to take, with instructors deciding the distribution of work within a semester, and program requirements influencing the semesters in which course workload might peak. Credit hours provide a common coursework accounting unit, but they explain little of students' reported workload compared with richer course and learning management system (LMS) information \autocite{pardos2023credit}. Early curricular analytics research identified mismatches between recommended course loads and students' academic performance \autocite{mendez2014curricular} and developed metrics to inform course sequencing and semester planning \autocite{ochoa2016simple}. Course load analytics (CLA) extend this work by representing workload through time load, mental effort, and psychological stress. Prior CLA work estimated course-level workload for courses without direct survey data and used those estimates to study student pathways \autocite{borchers2023insights}. More recent work has begun to examine how workload changes from week to week using surveys and learning management system data \autocite{sargent2026beyond}. This work has focused largely on time demands and perceived difficulty. Less is known about how multiple dimensions of workload develop across a semester, whether they follow distinct temporal patterns, and whether those patterns form recognizable workload signatures across courses and academic programs.

This temporal structure matters because conventional course-load measures (e.g., credit hours or ECTS) summarize an entire course with a single value. Exams, assignments, projects, and breaks create substantial variation across the semester. Daily diary research shows that university students' study time changes systematically across an academic term \autocite{liborius2019study}. Recent learning analytics work likewise finds that weekly workload peaks and changes relate to perceived difficulty and learning, and that LMS-based time-on-task aligns with weekly self-reports in engineering courses \autocite{sargent2026beyond}. Yet time spent is only one dimension of workload. A week with relatively little time demand might still involve high mental effort or psychological stress. Describing these dimensions jointly offers a richer account of how workload develops over a semester and whether different courses exhibit distinct temporal workload signatures.

Weekly workload also matters because different learning analytics uses require different information. LMS traces capture activity recorded in the platform, while workload ratings capture students’ experienced time demands, mental effort, and psychological stress. For example, LMS data may miss offline work that contributes to cognitive demand. This distinction affects what institutions can do with workload analytics. Advisors may benefit from information that helps them anticipate demanding weeks for students before they occur. Instructors may benefit from evidence about when workload peaks and whether those peaks reflect time demands, mental effort, or stress. Programs considering curricular redesign need to identify recurring periods of concentrated burden across required courses. These uses also impose different information constraints. Retrospective curriculum review can draw on target-week activity, estimation for unsurveyed courses requires signals that transfer across courses, and proactive advising requires information available before the target week begins. Comparing these settings shows which data sources support different practical uses of temporal workload analytics and which aspects of student workload remain invisible in LMS traces.
We therefore ask:

\noindent\textbf{RQ1:} How do time load, mental effort, psychological stress, and combined workload vary across the semester, and what temporal workload signatures emerge across these dimensions?

\noindent\textbf{RQ2:} How much workload variation occurs between courses, between weeks within a course, and among students within the same course-week?

\noindent\textbf{RQ3:} How well do course characteristics, semester timing, subject context, LMS traces, and prior workload ratings estimate weekly workload for unseen courses and support one-week-ahead prediction?

We extend CLA from course summaries to temporal analytics. We characterize workload signatures across multiple dimensions and quantify the source of weekly variation. For learning analytics, this creates several directions. Programs might examine whether required courses produce recurring workload peaks. Instructors might compare time demands with mental effort and stress across the semester. Student-facing systems might use repeated workload reports to support advance planning.

\section{Conceptual Background}

\subsection{Workload as a multidimensional temporal experience}

Higher-education research has long distinguished time spent studying from experienced workload. Students' perceptions of workload depend on features including content, difficulty, assessment, and the learning environment \autocite{kember2004interpreting,kyndt2014time}. This distinction is also central to the Subjective Workload Assessment Technique, which separates time load, mental effort, and psychological stress \autocite{reid1988subjective}. The dimensions provide different information about why a period of study is demanding. Time load reflects demands on available time, mental effort reflects cognitive demands, and psychological stress reflects experiences such as frustration, anxiety, and uncertainty.

Workload also has a temporal distribution. Assessments and other course demands produce periods of higher and lower intensity, and prior studies have documented substantial changes in student workload across academic terms. Studies of engineering curricula, for example, find workload increases around assessments and when deadlines from several courses coincide \autocite{gerrard2017overworked}. Temporal learning analytics provides a broader framework for studying such patterns. Molenaar and Wise distinguish the passage of time from the ordering of learning events, with the former capturing where activities occur in time and how their frequency, duration, or rate develops \autocite{molenaar2022temporal}. Recent learning analytics research has similarly used time-series approaches to identify changes in learning processes that aggregate measures miss \autocite{alghamdi2025analytics}. Applied to workload, this perspective motivates examining a course as having a multidimensional temporal workload signature: the development of its time demands, mental effort, and psychological stress across the academic term. Such signatures permit questions about whether workload dimensions rise and fall together, whether courses differ mainly in their overall level or also in their temporal pattern, and how much weekly experience varies among students exposed to the same course and week.

\subsection{What workload is observable from learning analytics data?}

Temporal workload also presents a construct-measurement problem. Learning management systems observe selected student actions rather than workload directly. Even estimates of time-on-task depend on decisions about session boundaries, inactivity, and the activities recorded by a particular platform \autocite{kovanovic2015time}. More generally, trace-based learning analytics require evidence that observed actions support the intended interpretation of the underlying construct \autocite{winne2020construct}. This issue is especially relevant for multidimensional workload because mental effort and psychological stress need not leave the same behavioral traces as time spent working.

Course context creates a related problem of generalization. LMS use reflects course design and instructional conditions. Workload analytics therefore face two related questions, that is, which temporal aspects of experienced workload are visible in behavioral traces, and which patterns generalize to courses without direct workload reports? Separating course context, calendar timing, and LMS activity allows us to examine these questions directly. It also establishes the measurement basis needed before temporal workload analytics are used for curricular review, advising, or advance identification of demanding periods.

\section{Methods}

\subsection{Setting and sample}

The study took place during the 2024 spring semester at a small private college in the northeastern United States that used Moodle as its LMS. Data collection was approved by an institutional review board, and all participants provided informed consent. Participants who completed the study received a \$200 Amazon gift card.

Fifty-two students completed repeated weekly workload surveys about their enrolled courses. We analyzed 2,235 ratings across 241 student-course pairs and 122 courses from Weeks 1-15. Data for Week 14 were unavailable due to an apparent export error. Across the 14 observed weeks, students rated a median of 12 weeks per student-course pair (IQR 5-14). Students submitted 66.2\% of all possible weekly ratings and 94.6\% of ratings between their first and last response for each course. Weekly respondent counts ranged from 32 to 51. Courses had a median of one respondent (IQR 1-2), and 731 of 1,238 course-weeks (59\%) had one rating. We linked survey responses to Moodle records when the corresponding course was available in the LMS data. The resulting LMS-linked sample contained 747 combined-workload ratings from 42 students across 40 surveyed courses and 407 distinct course-weeks. Of these course-weeks, 231 (57\%) were represented by a single student rating.
RQ1 and RQ2 use the full sample and RQ3 the LMS-linked subset.

\subsection{Weekly workload measures}

We measured weekly workload using the higher education adaptation of SWAT reported in \textcite{pardos2023credit}, with items referring to individual weeks. Time load captures hours spent on coursework, including instruction (0-5, 6-10, 11-15, 16-20, 21-25, and 26+ hours). Mental effort captures the concentration and attention required for assignments and studying (five categories from very low to very high). Psychological stress captures the frequency of confusion, frustration, or anxiety while learning course material or completing assignments (five categories from nearly never to nearly always).
We also construct a combined workload measure as the arithmetic mean of the three original item scores. The positive intercorrelations reported by \textcite{pardos2023credit} ($r=.54$ to $.67$) and observed in our data (Section~\ref{sec:rq1}) motivate a joint index of overall workload. We retain the original scales for comparability with prior CLA work. For analyses at the course-week level, we average available student ratings within each course and week. This aggregation represents the average reported workload associated with a course at a particular point in the semester while retaining the response-level data for analyses concerned with variation among students experiencing the same course-week.

\subsection{Course, calendar, and LMS features for prediction and model training}

\textit{Course and enrollment features} describe relatively stable institutional context: credit hours, class size, historical mean course GPA and GPA SD, prerequisite status, and non-letter-grading status. \textit{Calendar features} include centered semester week, squared centered week, and a spring-break indicator. We also map courses into four subject families (health, STEM, business, and other) based on their department prefixes. \textit{Moodle features} summarize recorded activity within each course-week using nine measures of submissions, quizzes, forum activity, and total activity, including both event and user counts. Count-based measures are divided by class size. These features capture activity visible to Moodle and exclude work completed outside the platform. The available Moodle information differs by prediction setting. For retrospective estimation of an already completed week, models may use same-week Moodle activity. For one-week-ahead monitoring, target-week activity is unavailable, so models use only information observed before the target week, including lagged Moodle activity from week $w-1$ and earlier workload ratings.\footnote{Analysis code is available at \url{https://github.com/CAHLR/weekly-workload-trends}.}

\subsection{Data Analysis Methods}

RQ1 asks how time load, mental effort, psychological stress, and combined workload change across the semester. We calculate mean workload for each course-week and then average across course-weeks within each semester week. Course-weeks receive equal weight in these trajectories so that courses with more survey respondents do not contribute disproportionately to the weekly pattern. We estimate pointwise 95\% confidence intervals using 2,000 bootstrap resamples clustered by student. For sensitivity analyses, we restrict RQ1 to students responding in at least 12 weeks and RQ1 and RQ2 to LMS-linked courses.
We examine each workload dimension separately to identify similarities and divergences in their semester trajectories. We also compute pairwise correlations among time load, mental effort, and psychological stress using course-week means. These analyses describe whether the dimensions move together over time and whether a combined workload score obscures dimension-specific temporal patterns.

RQ2 asks where variation in weekly workload occurs. We decompose variation of student responses into differences between courses, differences between weeks within the same course, and differences among students rating the same course in the same week.
The between-course component captures variation in mean reported workload across courses. The within-course, between-week component captures temporal variation around each course's own mean. The remaining within-course-week component captures variation among ratings of the same course and calendar week. We report the proportion of total sums of squares associated with each component for time load, mental effort, psychological stress, and combined workload. This descriptive decomposition quantifies the relative contribution of each level to observed workload variation.

RQ3 examines which information supports two tasks. The first is retrospective estimation for a course whose workload has not been directly surveyed. The second is forecasting, using only information available before the target week.

\subsubsection{Unseen-course estimation}

For unseen-course estimation, the outcome is mean combined workload for each course-week. We use five-fold cross-validation grouped by course. All observations from a course are assigned to the same fold, so every prediction for a held-out course is produced by a model that has observed no workload ratings from that course.
We compare four primary information sets. The first is a training-fold mean baseline. The second uses portable course and enrollment characteristics together with calendar features. The third adds same-week Moodle activity rates to this specification. The fourth uses subject-family information together with calendar features. We also estimate calendar-only and subject-family-only models using the same grouped validation design and test interactions between subject family and the linear and quadratic week terms.

Regularized linear models use ridge regression, with the penalty selected through nested grouped validation within each training fold. Mean absolute error ($MAE$) is the primary evaluation metric because it retains the scale of the workload measure and supports direct interpretation of prediction error. We also report the correlation between observed and predicted course-week workload to describe how well models recover relative differences across observations. Differences in $MAE$ are evaluated using 2,000 bootstrap resamples clustered by course.

\subsubsection{One-week-ahead monitoring}

For prospective monitoring, we use an expanding-window evaluation beginning in Week 4. To predict workload in week $w$, each model is trained only on observations from earlier weeks. This prevents information from the target week or later weeks from entering the forecast.
The primary comparison uses a common sample of 308 course-weeks from 36 courses for which at least one earlier course-week workload rating is available. We compare four information sets: an expanding-window mean baseline, enrollment and calendar information, enrollment and calendar information plus lagged Moodle activity from week $w-1$, and the most recent observed workload rating for the course. Target-week Moodle activity is excluded from all forecasts.

We again report $MAE$ as the primary metric and correlations between predictions and observed workload as a secondary measure. Paired differences in prediction error are evaluated with bootstrap resampling clustered by course.
Because course-level histories average across students, we conduct a companion analysis at the student level. This analysis includes 551 ratings from 36 students who have an earlier rating for the same course. We compare the student's own most recent workload rating with the expanding mean workload previously observed for the course. Differences in MAE are evaluated using bootstrap resampling clustered by student. This comparison tests whether a recent person-and-course-specific report contains information beyond the workload history aggregated across students.

\section{Results}

\subsection{RQ1: Time load, mental effort, and stress follow distinct semester trajectories}
\label{sec:rq1}

\begin{figure}[ht]
\centering
\includegraphics[width=0.8\linewidth]{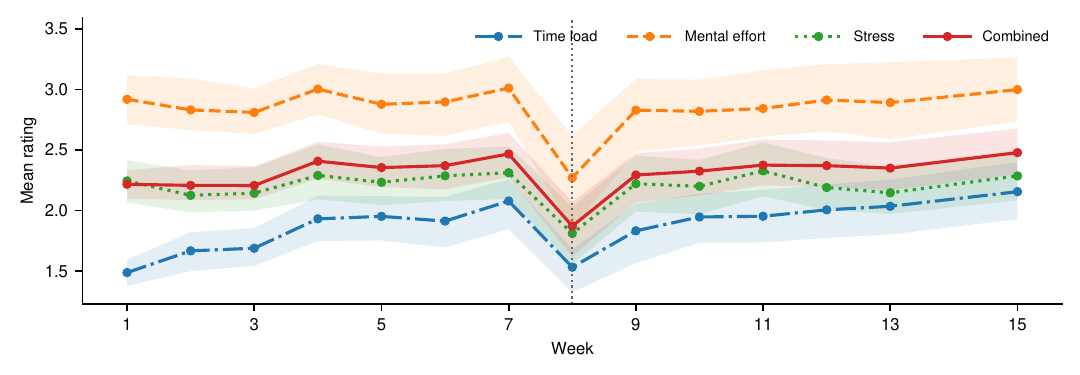}
\caption{Mean self-reported workload ratings by semester week. Shaded areas show pointwise 95\% confidence intervals. The vertical line marks spring break.}
\label{fig:trajectory}
\end{figure}

The weekly averages reveal three recurring features of the semester (Figure~\ref{fig:trajectory}). First, the dimensions separate at the start of the term. Mental effort shows an initial local peak in Week 1 (2.92), falling to 2.81 in Week 3, while time load rises from 1.49 in Week 1 to 1.93 in Week 4. Second, all three dimensions fall during spring break in Week 8. Third, time load rises again late in the semester, reaching its highest mean in Week 15 (2.16). Combined workload rises from 2.22 in Week 1 to 2.47 in Week 7, falls to 1.87 during spring break, and reaches 2.48 in Week 15.

The dimensions also differ in how closely they move together across course-weeks. Mental effort and psychological stress correlate at $r=.67$. Time load correlates more moderately with mental effort ($r=.51$) and stress ($r=.57$). These patterns matter because a single combined score hides changes in workload composition. Mental effort is already high in Week 1, before time demands build, and remains relatively consistent outside spring break. Restricting the sample to students responding in at least 12 weeks yielded similar weekly profiles ($r=.88$ to $.98$). The early rise in time load, spring-break decline, and subsequent rise in time load also held in the LMS-linked sample, where mental effort reached its semester maximum in Week 1.

\subsection{RQ2: Variance decomposition by course, week, and student rater}

Course identity accounts for the largest share of variation in every workload dimension (Table~\ref{tab:variance}). For combined workload, 54\% of variation lies between courses, 21\% lies between weeks within a course, and 25\% lies within the same course-week. Time load has a similar course-level share at 50\%. Mental effort and stress are less concentrated at the course level, at 48\% and 47\%, respectively, and each has approximately 30\% of its variation within the same course-week. As a robustness check, the variance shares for LMS-linked courses differed by at most five percentage points.

About one fifth to one quarter of variation in each dimension occurs between weeks within the same course. For mental effort and stress, differences among students exposed to the same course in the same week are larger than the week-to-week component. Weekly workload therefore has both a course signature and meaningful temporal and person-specific variation.

\begin{table}[ht]
\caption{Descriptive decomposition of response-level workload variation. Shares sum to approximately 1 within each row.}
\label{tab:variance}
\centering
\small
\begin{tabular}{lccc}
\toprule
Construct & Between course & Within course, by week & Within course-week \\
\midrule
Time load & .50 & .24 & .26 \\
Mental effort & .48 & .21 & .31 \\
Psychological stress & .47 & .24 & .30 \\
Combined workload & .54 & .21 & .25 \\
\bottomrule
\end{tabular}
\end{table}

\subsection{RQ3: Prediction improves with local course context and prior workload reports}

\subsubsection{Estimating weekly workload for unseen courses}

For unseen courses, predicting the training-fold mean yielded MAE 0.76. Course and enrollment characteristics combined with calendar timing reduced MAE to 0.71 ($r=.32$), although this improvement was not statistically significant ($p=.14$). Adding same-week Moodle activity provided no further improvement (MAE $=0.74$, $r=.21$). In contrast, subject family combined with calendar timing reduced MAE to 0.596 ($r=.57$), a 22\% improvement over the mean baseline ($p=.002$). Calendar features alone yielded MAE 0.75 ($r=.03$), whereas subject family alone yielded MAE 0.60 ($r=.57$). Subject family therefore accounts for most of the improvement over the mean baseline. Adding subject-family interactions with the linear and quadratic week terms reduced MAE from 0.596 to 0.585 ($p=.170$) with the improvement's 95\% CI being $[-.012,.037]$.

\subsubsection{Forecasting workload one week ahead}

On the common sample of 308 course-weeks, enrollment and calendar information predicted next-week combined workload with MAE 0.53 and $r=.72$. Adding lagged Moodle activity did not improve forecasting (MAE $=0.54$, $r=.70$). The most recent course-week rating yielded MAE 0.43 and $r=.78$, a paired MAE improvement of 0.09 over enrollment and calendar information ($p=.018$). Thus, once direct workload history was available, prior ratings predicted the following week more accurately than lagged Moodle activity.
The student-level analysis showed a similar advantage for person-specific history. Among 551 ratings with an earlier rating for the same course, a student's previous rating predicted the next rating with MAE 0.51 ($r=.74$), compared with MAE 0.62 for the expanding course mean ($p=.006$). This result aligns with the variance decomposition, which showed substantial differences among students experiencing the same course-week.

\section{Discussion}

This study provides a weekly account of perceived course workload across an academic semester. Workload is neither a fixed property of a course nor a single experience that rises and falls uniformly over time. Time load, mental effort, and psychological stress show distinct temporal signatures, while substantial variation also persists between courses and between students taking the same course in the same week. The prediction analyses show that some of this weekly structure is recoverable from curricular context and calendar timing, while repeated workload reports add information that LMS activity does not consistently recover. These findings extend course load analytics from estimating how demanding courses are on average toward characterizing when different forms of burden arise, how consistently students experience them, and what information is needed to anticipate them.

\subsection{RQ1 and RQ2: What Explains Weekly Workload?}

The variance decomposition quantifies the variation in workload at the course, course-week, and student rating levels. For combined workload, 54\% of variation occurs between courses, 21\% between weeks within courses, and 25\% within the same course-week. The corresponding student-level component is even larger for mental effort and psychological stress, where approximately 30\% of the observed variation occurs among students exposed to the same course in the same week. These estimates clarify what is lost when workload is represented only through credits, catalog information, or a semester-level course average. Such measures represent stable differences between courses, but they cannot identify unusually demanding weeks or students whose experience differs from the course-week average.

Mental effort shows an initial local peak in Week 1, when reported time load is at its lowest. Cognitive load theory provides one plausible explanation. Mental effort reflects cognitive resources allocated to task demands, and those demands depend partly on the interaction between task characteristics and learners' prior knowledge \autocite{paas2010cognitive}. At the start of a course, students encounter unfamiliar content, conventions, expectations, and task structures before routines and relevant schemas have developed. Greater familiarity later in the semester could reduce the cognitive resources needed to interpret and organize similar demands.

Mental effort ratings are themselves metacognitive judgments. \textcite{scheiter2020mental} argue that such ratings depend partly on the cues learners use to infer their own effort and need not map perfectly onto objective cognitive resource allocation. Week 1 also contains institutional processes that are difficult to separate from learning itself, including course shopping, schedule adjustment, and the formation of new routines. Students experience the beginning of the semester as cognitively demanding before courses become maximally time intensive. This distinction matters for learning analytics because time-on-task alone would describe the start of the semester as comparatively light while overlooking the early mental effort students report.

The later semester shows a different signature. Time load rises during the first month and again toward the end of the term, while all three dimensions fall during spring break. Prior longitudinal research likewise finds systematic within-semester changes in study time, including increases around assessment periods \autocite{liborius2019study}. The contribution here is to show that these changes differ by workload dimension. A week with greater time demands is not necessarily a week with proportionally greater mental effort or stress. Analyses that collapse these dimensions into a single measure therefore obscure potentially meaningful differences in how academic demands are experienced.
This distinction creates a concrete use case for curriculum analytics. A department reviewing only course-average workload might identify persistently demanding courses but miss weeks when several otherwise reasonable courses become demanding simultaneously. Weekly workload data make those two cases distinguishable. The first suggests a course-level issue. The second suggests a coordination issue across courses. Future analytics systems could therefore support curriculum review by identifying recurring cross-course workload concentrations, especially around assessment periods, rather than treating every workload peak as a property of the focal course.

\subsection{RQ3: How Predictable Is Weekly Workload?}

For unseen courses, subject family and semester timing reduced MAE from 0.76 to 0.596, a 22\% improvement over the mean baseline. This is similar in magnitude to error reductions reported for semester-level CLA, including 21.9\% in \textcite{borchers2023insights} and 17.1\% in cross-institution models using shared features \autocite{borchers2026generalizability}. The calendar-only and subject-only comparisons indicate that most of the predictive improvement reflects differences across subject families. Despite the distinct semester trajectories in RQ1, broad calendar features provided little additional predictive information for unsurveyed courses. The modest gain from subject-by-week interactions motivates testing subject-specific workload trajectories in larger samples. Estimating when workload peaks within specific courses thus warrants repeated workload measurements.

Moodle activity contributed little beyond this contextual information. Same-week activity did not improve unseen-course estimation, and lagged activity did not improve one-week-ahead forecasting. This differs from work linking LMS activity to weekly time-on-task \autocite{sargent2026beyond}. LMS traces are more directly related to time spent in observable online activity, whereas our combined workload measure also includes mental effort and psychological stress. Consistent with this distinction, mental effort and stress were more strongly related to each other than either was to time load. The results therefore identify a measurement limit of LMS traces: they describe observable activity, but do not fully recover students' experienced workload.

Direct workload history further improved forecasting. Course-level and student-specific prior ratings outperformed institutional and LMS information, consistent with the course-level and within-course-week student differences identified in RQ2. This creates a practical tradeoff between reporting burden and forecast accuracy whereby administrative data provide an initial estimate, while sparse repeated workload reports could update that estimate with course- and student-specific information. Future work should test whether periodic or adaptively sampled workload reports retain most of this predictive value.

\subsection{Implications for Learning Analytics}

The findings suggest three distinct roles for workload analytics. These perspectives extend temporal workload analysis to curriculum analytics, which has examined course choices, sequencing, and program-level planning \autocite{srivastava2024curriculum}. Temporal workload profiles could help distinguish where redesign is needed: recurring peaks within a course could motivate changes to assignment timing or course design, whereas overlapping peaks across required courses could motivate program-level changes to sequencing, scheduling, or coordination. Future work could combine pathway and course-choice data with temporal workload profiles to identify where workload concentrations arise across programs and evaluate whether course- or curriculum-level redesign changes those patterns. We elaborate on three future directions.

First, retrospective curriculum analysis can separate stable course differences from recurrent weekly peaks. A program could identify a course that is consistently demanding across the semester, a course with isolated high-demand periods, or a set of courses whose peaks repeatedly coincide. These patterns imply different curricular responses. Second, workload forecasting can support prospective planning. Subject context provides initial workload estimates for unsurveyed courses. Repeated workload ratings improve forecasts and could help advisors and curriculum committees anticipate periods of high demand. These analytics could make the timing of high-intensity semester periods visible and may improve advising and student preparedness. Third, student-level support requires information beyond the course average. Roughly one quarter to one third of workload variation occurs among students experiencing the same course-week, depending on the dimension. Student-specific prior ratings also outperform course means for forecasting individual workload. Systems intended for advising or self-regulation should therefore avoid assuming that a course-week has one workload value shared by every student. Repeated self-report provides information about this heterogeneity that neither enrollment records nor LMS behavior fully recover.

\subsection{Limitations and Future Work}

This study covers one semester at one small institution, with 52 students, and more than half of course-week means rely on a single rater. Studies with more raters per course could distinguish course and week effects from student-specific reporting tendencies. Replication across semesters and institutions is needed to test which temporal patterns generalize beyond local calendars, curricula, and student populations. Such studies could also assess whether common subject categories support workload prediction across institutions. Mental-effort ratings are also metacognitive judgments that can be systematically different from effective cognitive load \autocite{scheiter2020mental}, so future studies of objective load may test our proposed explanation for the initial mental effort spike we observed. Future studies should combine repeated workload ratings with task characteristics and richer behavioral or physiological measures, while also testing the practical value of temporal workload analytics with instructors, advisors, curriculum committees, and students. Such work should examine whether these representations improve advising, curriculum review, and course coordination, while avoiding the assumption that demanding weeks are inherently problematic and weighing the value of repeated self-report against its reporting burden.

\section{Conclusion}

Course load analytics has largely treated workload as a course-level quantity, leaving unclear how workload changes across a semester, whether its dimensions follow different temporal patterns, and how well those patterns can be anticipated from data. We examined weekly time load, mental effort, psychological stress, and their composite across undergraduate courses to characterize this temporal structure.
Weekly workload showed substantial structure at several levels. Courses differed in their typical workload, workload changed systematically across semester weeks, and students in the same course-week still reported different experiences. The dimensions also followed distinct trajectories. Most notably, mental effort showed an early local peak when time load was lowest, while time demands increased later in the term. For unseen courses, local subject context and semester timing reduced prediction error by 22\% relative to a mean baseline, whereas LMS activity added little. The predictive improvement primarily reflected subject context. Once direct workload ratings were available, prior reports provided stronger one-week-ahead forecasts than lagged LMS activity.
These findings extend course load analytics from semester-level summaries toward temporal workload analytics. Weekly, multidimensional workload profiles make visible when demands arise and how their composition changes across the semester. This creates a stronger basis for curricular review, academic advising, and student-facing systems aimed at helping students anticipate and plan for demanding periods.

\phantomsection
\printbibliography

\end{document}